\documentclass[10pt,twocolumn,letterpaper]{article}

\usepackage[T1]{fontenc} 

\usepackage[pagenumbers]{cvpr} 

\usepackage{cuted}      
\usepackage{currfile}
\usepackage{caption}
\usepackage{booktabs}
\usepackage{amsmath,amssymb,amsthm}
\usepackage{algorithm}
\usepackage{algpseudocode}
\usepackage{xspace}

\newcommand{\method}{DCBD\xspace}
\newcommand{\cconv}{\circledast}
\newcommand{\sx}{\sigma_x}
\newcommand{\sk}{\sigma_k}
\newcommand{\sy}{\sigma_y}

\theoremstyle{remark}

\newcommand{\NattrExact}{74}

\newcommand{\NspeedBdps}{17--26}
\newcommand{\NspeedPlain}{3.3}

\definecolor{cvprblue}{rgb}{0.21,0.49,0.74}
\usepackage[pagebackref,breaklinks,colorlinks,allcolors=cvprblue]{hyperref}
\usepackage[capitalize]{cleveref}

\def\confName{CVPR}
\def\confYear{2027}

\title{Decoupled Annealing of Image and Operator\\with Diffusion Models for Blind Deconvolution}

\author{
Hao Chen \quad Renzheng Zhang \quad Jichuan Tang \\
University of Notre Dame \\
{\tt\small \{hchen27, rzhang4, jtang4\}@nd.edu}
\and
Wenlan Wei \\
Microsoft \\
{\tt\small wenlanwei@microsoft.com}
}

\begin{document}
\maketitle
\begin{abstract}
Diffusion models provide expressive priors for a broad range of inverse problems, with distinct priors capturing complementary information about the latent image and blur kernel in blind deconvolution. Integrating these priors into the reconstruction pipeline naturally leads to joint estimation of the image and kernel. However, the image and kernel are identifiable at different noise levels and therefore require different levels of effort from their respective denoisers for recovery. Accordingly, we propose Dual-DeCoupled Blind Deconvolution (\method), a framework that allows the image and kernel diffusion priors to operate on independent schedules while coordinating their updates using the current estimate of the other variable. This design covers both broad and thin blur kernels, reduces the total number of neural function evaluations (NFEs), and improves the stability of kernel and image reconstruction. Experiments demonstrate state-of-the-art restoration quality among diffusion-based blind deconvolution methods across a wide range of noise levels and types, highlighting the effectiveness and robustness of the proposed framework. \url{https://github.com/haochen27/DCBD.git}
\end{abstract}

\section{Introduction}
\label{sec:intro}

Inverse problems recover an unknown signal $x$ from a measurement $y = \mathcal{A}(x) + n$, where the forward operator $\mathcal{A}$ models the acquisition and $n$ is measurement noise. Standard solvers normally assume that $\mathcal{A}$ is known~\cite{chung2023dps,kawar2022ddrm}. However, in many imaging systems, the operator parameters $\phi$ depend on careful calibration or are hard to characterize during the measurement, as in the case of camera shake and object motion in handheld photography~\cite{fergus2006removing,levin2009understanding}, atmospheric turbulence in astronomy~\cite{ayers1988iterative} and the point-spread function of a microscope~\cite{sarder2006deconvolution}. Estimating $\phi$ together with $x$ from $y = \mathcal{A}_\phi(x) + n$ defines a blind inverse problem~\cite{chung2023parallel,murata2023gibbsddrm}. When $\mathcal{A}_\phi$ is convolution with an unknown blur kernel $k$, so that $y = k \cconv x + n$, the task becomes blind deconvolution~\cite{kundur1996blind}. This problem is severely ill-posed, since many image and kernel pairs explain the same measurement and joint maximization over both unknowns even favors the blurred image itself paired with a no-blur kernel~\cite{levin2009understanding,levin2011efficient}.

Classical methods seek to resolve this ambiguity using image statistics that guide kernel estimation~\cite{fergus2006removing,chan1998total,levin2009understanding,levin2011efficient,pan2016dark}. In contrast, diffusion models~\cite{ho2020ddpm,song2021sde,karras2022edm} provide expressive learned priors for natural images and blur kernels~\cite{chung2023parallel}, enabling blind deconvolution by sampling from the joint posterior. Existing diffusion-based solvers pair an image diffusion prior with an explicitly parameterized kernel, which is either updated through EM-style or Gibbs alternation with the image iterations~\cite{laroche2024fastem,murata2023gibbsddrm} or fitted jointly with the input to a diffusion generator~\cite{chihaoui2024bird,wang2024dmplug}. However, alternating solvers are limited to the kernel types that their parameterizations can represent, while generator fitting requires backpropagation through the entire sampler, which is costly and amplifies errors in both estimates. As an alternative, parallel posterior sampling trains a separate diffusion model for the kernel and guides both reverse processes with likelihood gradients~\cite{chung2023parallel,chung2023dps}. Although parallel samplers gain generality from a learned kernel prior, they advance both priors along a common noise schedule and require costly differentiation through both denoisers at each step.

\begin{figure*}[t]
\centering
\includegraphics[width=0.95\linewidth]{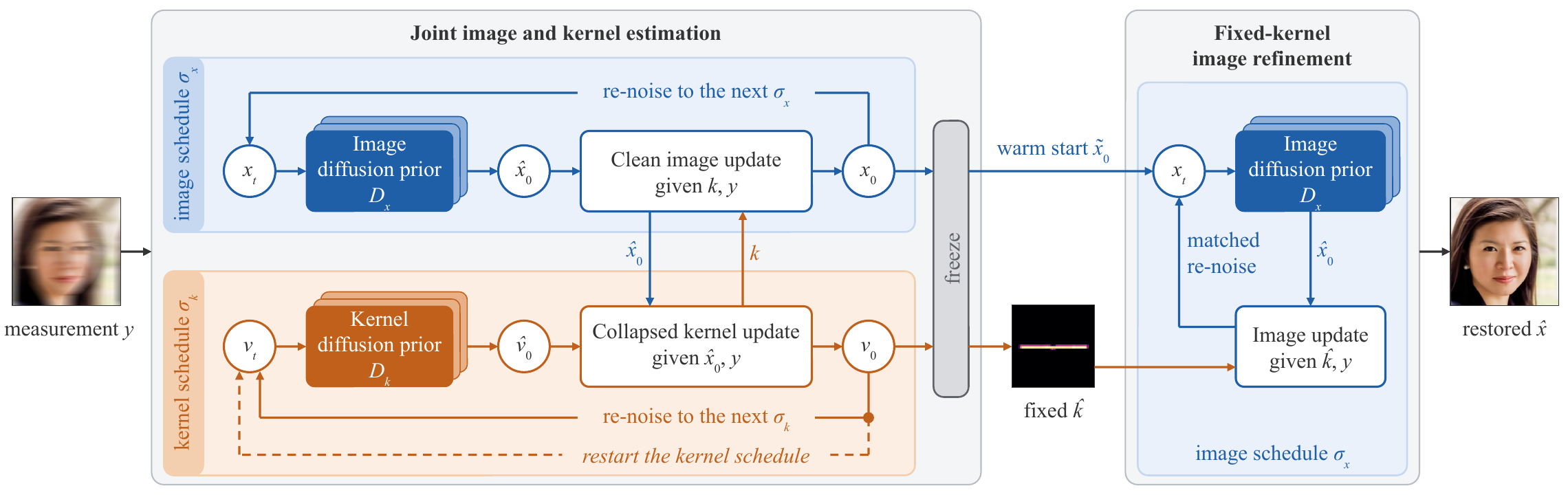}
\caption{\textbf{The pipeline of Dual-DeCoupled Blind Deconvolution (\method) for kernel and image refinement.} Stage 1: The image and kernel are jointly estimated on independent schedules. The kernel schedule restarts to refine the kernel once fine image detail emerges, and the kernel is then fixed at the freeze event. Stage 2: Fixed-kernel image refinement uses exact image updates to improve the perceptual quality of the restored image.}
\label{fig:pipeline}
\end{figure*}

Recent decoupled annealing methods~\cite{zhang2025daps,chen2026dapspp,wu2024pnpdm} separate the noise schedule from clean-variable sampling. At each noise level, the update reduces to a local optimization or sampling problem around a denoised reference, which provides the basis for independent schedules. As such, the image and kernel can each be estimated at the stage of annealing where it becomes identifiable, without sharing one noise schedule. Building on this principle, we propose Dual-DeCoupled Blind Deconvolution (\method), which updates the image and kernel on independent schedules, conditioning each update on the denoised estimate of the other variable (\cref{fig:pipeline}). Kernel estimation depends on the image frequencies resolved by the sampler. Early denoised images capture coarse structure, while the fine detail needed to identify thin camera-shake trajectories emerges later. Accordingly, the kernel schedule restarts once fine image detail is resolved. The refined kernel then supports further recovery of image detail. The update order also matters: fitting the image too closely to an inaccurate kernel propagates kernel error into the next image reference and suppresses the information needed to correct the kernel.
We evaluate \method on FFHQ and ImageNet using Gaussian, linear-motion, and camera-shake kernels of varying sizes under Gaussian and Poisson noise. Under Gaussian noise, \method achieves the best restoration quality among diffusion-based blind solvers on both datasets, handles broad blur and thin motion trajectories with a shared configuration, and runs faster than all compared methods using about 100 image-network forward passes. With the same Gaussian likelihood and a measurement-based noise estimate, the sampler also restores Poisson measurements, achieving the highest PSNR on both datasets at every tested photon count. Our main contributions are summarized below.
\begin{itemize}
\item \textbf{Decoupled image and kernel annealing} coordinates complementary diffusion priors on asynchronous schedules. Restarting the kernel schedule exploits newly resolved image detail, while re-annealing the image schedule with the recovered kernel enables fixed-kernel refinement.
\item \textbf{Closed-form clean-space updates} derived under a Gaussian model of image-reference error yield a collapsed kernel update and an exact image posterior mean. A self-consistency analysis explains why the image remains underfitted during joint estimation and motivates an update rule for correcting the kernel.
\item \textbf{Broad kernel coverage with efficient inference} is demonstrated under Gaussian noise, with ablations linking independent schedules to improved kernel recovery and image refinement to improved image quality. The same sampler also restores Poisson measurements across all tested photon counts.
\end{itemize}

\section{Related work}
\label{sec:related}

\subsection{Blind inverse problems and deconvolution}
\label{sec:related_blind}
A blind inverse problem recovers a signal from measurements whose forward operator is itself unknown~\cite{chung2023parallel,murata2023gibbsddrm}. In blind deconvolution, this operator is convolution with an unknown blur kernel, and we recover a latent RGB image $x$ and a blur kernel $k$ from
\begin{equation}
y = k \cconv x + n, \qquad n \sim \mathcal{N}(0, \sy^2 I),
\label{eq:forward}
\end{equation}
where $\cconv$ denotes circular convolution and $k$ is represented on a $64{\times}64$ canvas. With Fourier coefficients at frequency $f$, each color channel satisfies
\begin{equation}
Y(f) = K(f) X(f) + N(f).
\label{eq:fourier}
\end{equation}
Because the data constrain only the product $K(f)X(f)$, multiple image--kernel pairs can explain the same measurement simultaneously, and translations shift freely between the two unknowns: $k(\cdot - s) \cconv x(\cdot + s) = k \cconv x$. Priors on both unknowns resolve this ambiguity through the joint posterior
\begin{equation}
p(x, k \mid y) \propto p(y \mid x, k)\, p(x)\, p(k).
\label{eq:posterior}
\end{equation}
Classical methods constrain the latent image with sparse gradients or dark-channel statistics~\cite{fergus2006removing,pan2016dark}. Under such priors, joint image and kernel maximization can favor a no-blur explanation, while integrating over possible images gives a more reliable kernel estimate~\cite{levin2009understanding,levin2011efficient}. This principle motivates a collapsed kernel update, which is exact in Fourier space via convolution under a Gaussian model of image-reference error. Deep-prior methods~\cite{ren2020selfdeblur} fit image and kernel networks to each measurement, while supervised methods~\cite{nah2017deep,kupyn2018deblurgan} learn direct restoration mappings from paired blurred and sharp images.

\subsection{Diffusion models for inverse problems}
\label{sec:related_diffusion}
Pretrained score-based and denoising diffusion models~\cite{ho2020ddpm,song2021sde,karras2022edm,dhariwal2021adm} provide reusable image priors for restoration with a known measurement model. DPS~\cite{chung2023dps} and $\Pi$GDM~\cite{song2023pigdm} approximate likelihood guidance during reverse diffusion, DDRM~\cite{kawar2022ddrm} constructs measurement-conditioned transitions in the spectral domain, DiffPIR~\cite{zhu2023diffpir} separates denoising from data-consistency updates, and RED-diff~\cite{mardani2024reddiff} casts posterior approximation as variational optimization. DAPS~\cite{zhang2025daps} instead moves the measurement-conditioned update into clean image space. At each level of a decreasing noise schedule $\sigma_t$, it forms the denoised reference $\hat x_0 = D(x_t, \sigma_t)$, approximates $p(x_0 \mid x_t)$ by a Gaussian centered at $\hat x_0$, samples a clean image and re-noises it for the next level,
\begin{equation}
\begin{aligned}
x_0 &\sim p(x_0 \mid x_t, y) \propto \mathcal{N}(x_0; \hat x_0, r_t^2 I)\, p(y \mid x_0), \\
x_{t'} &= x_0 + \sigma_{t'}\epsilon.
\end{aligned}
\label{eq:daps}
\end{equation}
Clean-space sampling permits substantial measurement-driven corrections at each noise level, and re-noising decouples consecutive states, separating the noise schedule from clean-variable sampling. DAPS++~\cite{chen2026dapspp} further separates diffusion-based initialization from likelihood-driven refinement. In blind deconvolution, the likelihood couples the clean image to an unknown kernel, which needs its own prior and noise schedule.

\subsection{Blind deconvolution with diffusion models}
\label{sec:related_diffusion_blind}
BlindDPS~\cite{chung2023parallel} shows that separate diffusion priors capture complementary information about natural images and blur kernels, and couples the two reverse processes through DPS likelihood gradients on a common noise schedule. GibbsDDRM~\cite{murata2023gibbsddrm} combines DDRM image sampling with Langevin kernel sampling in a partially collapsed Gibbs sampler~\cite{vandyk2008pcg}, and Fast Diffusion EM~\cite{laroche2024fastem} uses diffusion-based image samples to approximate an expected log-likelihood, then updates the kernel by maximization with a kernel prior. BIRD~\cite{chihaoui2024bird} and DMPlug~\cite{wang2024dmplug} instead use a short deterministic diffusion sampler as an image generator and fit its input jointly with the kernel by backpropagation. \method retains the complementary image and kernel priors of BlindDPS and reuses its kernel model. However, unlike split-Gibbs samplers~\cite{li2025blindpnpdm,hu2026prism} and image-only decoupled annealing~\cite{zheng2026blindd3}, \method integrates out the image in the kernel update and anneals the image and kernel states asynchronously. The likelihood couples the clean image and kernel estimates drawn around their current denoised references, allowing newly resolved image details to inform kernel correction even when the two priors evolve at different noise levels. 

\section{Method}
\label{sec:method}
\begingroup
\AtBeginEnvironment{equation}{%
\setlength{\abovedisplayskip}{7pt plus 2pt minus 2pt}
\setlength{\belowdisplayskip}{7pt plus 2pt minus 2pt}
\setlength{\abovedisplayshortskip}{0pt plus 2pt}
\setlength{\belowdisplayshortskip}{5pt plus 2pt minus 2pt}
}

We introduce \method to solve blind deconvolution by separating image and kernel annealing (\cref{fig:pipeline}) and coupling diffusion priors on the two unknowns through the measurement likelihood. The image and kernel priors are diffusion models with denoisers $D_x(\cdot, \sigma)$ and $D_k(\cdot, \sigma)$, and a decoder maps the kernel state $v$ to a nonnegative, unit-sum kernel $k = \mathcal{D}(v)$. \Cref{sec:clocks} introduces the decoupled image and kernel schedules, \cref{sec:closed} derives the closed-form clean updates, and \cref{sec:onepass} develops kernel freezing and image refinement with the frozen kernel.

\subsection{Decoupled image and kernel annealing}
\label{sec:clocks}
The image and kernel become identifiable at different stages of annealing, so \method anneals a noisy image $x_t$ at level $\sx$ and a noisy kernel state $v_t$ at level $\sk$ on separate schedules. The union of their transition times on the shared axis $t \in [0, 1]$ defines a sequence of \emph{events}. At each event, we refresh the denoised references for the schedules that advance,
\begin{equation}
\hat x_0 = D_x(x_t, \sx), \qquad \hat v_0 = D_k(v_t, \sk),
\label{eq:refs}
\end{equation}
and sample the clean image and kernel from
\begin{equation}
\begin{aligned}
p(x_0, v_0 \mid x_t, v_t, y) \propto{}& \mathcal{N}(x_0; \hat x_0, \mathcal{R}) \, \mathcal{N}(v_0; \hat v_0, r_k^2 I) \, \\
&\mathcal{N}\big(y;\, \mathcal{D}(v_0) \cconv x_0,\, \sy^2 I\big).
\end{aligned}
\label{eq:clean}
\end{equation}
A reference remains fixed until its schedule advances, while the likelihood coordinates the clean image and kernel estimates. Here $\sy$ denotes the measurement noise level, on which the likelihood, the clean updates and the kernel freezing rule all depend. \method estimates it for each image from the normalized power spectrum $|Y(f)|^2/(HW)$, where $H$ and $W$ are the image height and width. For white Gaussian noise, this power is exponentially distributed with median $\sy^2 \ln 2$, and blur suppresses image content in the outer frequency band, so
\begin{equation}
\hat\sigma_y^2 = \operatorname*{median}_{|f| > 0.75 f_N} |Y(f)|^2/(HW) \,/\, \ln 2,
\label{eq:sigma}
\end{equation}
with $f_N$ the Nyquist frequency.

Each advancing schedule then re-noises its corresponding sample. We anneal the kernel schedule over the first 70\% of the run and then \emph{restart} it from the moderate level $\sk = 1$, which independent schedules allow without re-noising the image. At this stage, the image has resolved the fine detail needed to identify thin kernels, allowing a second kernel descent to refine their structure.

\subsection{Closed-form clean updates}
\label{sec:closed}
Both clean updates depend on how accurate the image reference $\hat x_0$ is at each frequency $f$. Under a Gaussian image model with power spectrum $P_X(f)$, the posterior-mean denoiser at noise level $s$ has error spectrum
\begin{equation}
E_s(f) = \frac{s^2 P_X(f)}{P_X(f) + s^2},
\label{eq:errspec}
\end{equation}
which approaches $s^2$ at low frequencies, where image power dominates, and falls to $P_X(f)$ at high frequencies, where the image carries little power. We model the image power as $P_X(f) = c/|f|^2$~\cite{field1987natural}, with $c$ fitted to the lowest frequencies of $y$, which are preserved by blur. We assign the reference covariance $\mathcal{R}$ a Fourier spectrum $R(f)$ of this form, scaled as a multiple of $E_s$ at a chosen level $s$, so that each update trusts the reference according to how well it is resolved at each frequency. Under circular convolution, the clean posterior is diagonal in Fourier space, so the image can be integrated out for the kernel update and its conditional computed exactly for the image update.

\begin{algorithm}[t]
\caption{\method with joint image and kernel estimation and fixed-kernel image refinement}
\label{alg:dcbd}
\small
\begin{algorithmic}[1]
\Require measurement $y$, denoisers $D_x, D_k$
\State $\hat\sigma_y \gets$ \cref{eq:sigma};\; $x_t, v_t \sim \mathcal{N}(0, \sigma_{\max}^2 I)$ \Comment{joint estimation}
\For{each event of the merged image and kernel schedules}
  \State refresh $\hat x_0, \hat v_0$ for the schedules that advanced (\cref{eq:refs})
  \State $v_0 \gets$ Langevin on the collapsed posterior (\cref{eq:collapsed})
  \State $x_0 \gets$ under-fitting gradient steps from $\hat x_0$ given $\mathcal{D}(v_0)$
  \State fix the gauge; \textbf{if} the freezing rule holds: $\hat k, \tilde x_0 \gets \mathcal{D}(v_0), x_0$; \textbf{break}
  \State re-noise the advancing states (kernel restart at 70\%)
\EndFor
\State $x_t \gets \tilde x_0 + \sigma_r \epsilon$ \Comment{image refinement}
\For{image levels $\sx = \sigma_r, \dots, \sigma_{\min}$}
  \State $\hat x_0 \gets D_x(x_t, \sx)$;\; $x_0 \gets M$ of \cref{eq:exact} with $\hat k$
  \State $x_t \gets$ re-noise $x_0$ by \cref{eq:renoise}
\EndFor
\State \Return $x_0, \hat k$
\end{algorithmic}
\end{algorithm}

\paragraph{Kernel update and error estimate.} Integrating $x_0$ out of the clean posterior gives the kernel posterior
\begin{equation}
\begin{aligned}
p(v_0 \mid x_t, v_t, y) \propto{}& \mathcal{N}(v_0; \hat v_0, r_k^2 I) \\
&\times \prod_f \mathcal{N}\!\big(Y(f);\, K(f) \hat X_0(f),\, \\
&\hphantom{{}\times \prod_f \mathcal{N}\!\big(}\sy^2 + |K(f)|^2 R(f)\big),
\end{aligned}
\label{eq:collapsed}
\end{equation}
in which image uncertainty enters the kernel likelihood as the variance term $|K|^2 R$. Joint mode estimation of $(x_0, v_0)$ is biased toward undersized kernels under sparse image-gradient priors~\cite{levin2009understanding}, and integrating over possible images around the reference avoids this bias. With $R = E_{\sx}$, this posterior is exact and peaks at the true kernel in expectation, while an $R$ that is too large at high frequencies broadens thin trajectories (supplementary Sec.~S1). We sample the kernel with Langevin dynamics~\cite{roberts1996langevin} on $v$, where each step takes
\begin{equation}
v_0 \leftarrow \Pi\Big[v_0 - \eta_k\big(\nabla_{v_0}\mathcal{E} + (v_0 - \hat v_0)/r_k^2\big) + \sqrt{2\eta_k}\,\xi\Big],
\label{eq:langevin}
\end{equation}
with $\mathcal{E}$ the negative log-likelihood of this posterior, step size $\eta_k$, $\xi \sim \mathcal{N}(0, I)$ and $\Pi$ the projection onto $[-1, 1]$. In Fourier space, the gradient of $\mathcal{E}$ pulls $K$ toward the data fit $Y / \hat X_0$ where the reference resolves the image. At frequencies the reference leaves unresolved, the residual $|Y - K \hat X_0|^2$ contains measurement noise and blurred detail missing from the reference, and the gradient moves the predicted power $\sy^2 + |K|^2 R$ toward this residual, raising $|K|$ when the residual is larger and lowering it when it is smaller. At these frequencies, the measurement power thus constrains the magnitude of $K$, though not its phase, before the image resolves them.

\paragraph{Exact image update.} Given $k$, the image conditional of the clean posterior is Gaussian and diagonal in Fourier space, with mean and variance
\begin{equation}
\begin{aligned}
M(f) &= \frac{\bar K Y / \sy^2 + \hat X_0 / R(f)}{|K|^2 / \sy^2 + 1 / R(f)}, \\
\Sigma(f) &= \frac{1}{|K|^2 / \sy^2 + 1 / R(f)}.
\end{aligned}
\label{eq:exact}
\end{equation}
\method takes the mean $M$ as the clean image, and $\Sigma$ enters the re-noising below. The exact mean is a Wiener-type solve~\cite{wiener1949extrapolation}. With $R = \rho^2 E_{\sx}$ and $\rho = 0.5$, its data weight $|K|^2 R / \sy^2$ adapts to each noise level, whereas a truncated Landweber iterate~\cite{landweber1951iteration} has an implicit prior strength that depends on the step count. Re-noising has to account for the error the mean already carries, so we add only the noise needed to bring its error spectrum $\Sigma(f)$ to the next level,
\begin{equation}
x_{t'} = x_0 + \mathcal{F}^{-1}\Big[\sqrt{\max\big(\sigma_{t'}^2 - \Sigma(f), 0\big)}\;\mathcal{F}[\epsilon]\Big],
\label{eq:renoise}
\end{equation}
so that the next state has error spectrum $\sigma_{t'}^2$ at every frequency, matching the denoiser's expected noise level. For $\sy \ge 0.15$, we use white re-noising instead.

\subsection{Image refinement with frozen kernel}
\label{sec:onepass}
The exact image update fits the image to the current kernel, so applying it during joint estimation transfers kernel error into the next denoised reference. If the image update is data-dominated, then $X_0 \approx Y / \hat K$ wherever the data resolve the image, so the next reference agrees with the wrong kernel and kernel correction stalls in this self-consistency trap.%
\label{sec:twopass}
We therefore keep the image under-fitted with a few gradient steps on the data term while the kernel is estimated, and freeze the kernel once its Fisher information $I(f) = |\hat X_0|^2 / (\sy^2 + |K|^2 R)$ saturates at the data limit, which happens when $\sx$ falls to a small multiple of $\sy$ after the kernel restart. With the kernel frozen, no kernel correction remains for the trap to stall, so exact fitting can act at every level, including the coarse image structure formed during joint estimation. \method therefore re-noises the joint-estimation image $\tilde x_0$ to $\sigma_r = 10$ and descends the image schedule again with the frozen kernel $\hat k$, applying the exact update with matched re-noising at every level and more accurate ODE references in place of the single Tweedie steps of joint estimation.

\endgroup

\section{Experiments}
\label{sec:experiments}
\begin{table*}[t]
\centering
\caption{Quantitative comparison (LPIPS, SSIM, PSNR) and kernel accuracy (MNC) of blind deconvolution on FFHQ and ImageNet under Gaussian noise at low and high noise levels and under Poisson noise at 100 and 255 photons. With reference kernel: \method's image update with the ground-truth kernel. \textbf{Bold}: best blind result.}
\label{tab:main}
\footnotesize
\setlength{\tabcolsep}{7pt}
\begin{tabular}{l cccc cccc}
\toprule
& \multicolumn{4}{c}{FFHQ} & \multicolumn{4}{c}{ImageNet} \\
\cmidrule(lr){2-5} \cmidrule(lr){6-9}
Method & LPIPS$\downarrow$ & SSIM$\uparrow$ & PSNR$\uparrow$ & MNC$\uparrow$ & LPIPS$\downarrow$ & SSIM$\uparrow$ & PSNR$\uparrow$ & MNC$\uparrow$ \\
\midrule
\multicolumn{9}{l}{\textit{Gaussian noise, $\sigma_y = 0.05$}} \\
BlindDPS~\cite{chung2023parallel} & 0.209 & 0.719 & 24.99 & \textbf{0.87} & 0.326 & 0.562 & 20.95 & 0.82 \\
GibbsDDRM~\cite{murata2023gibbsddrm} & 0.195 & 0.747 & 25.42 & 0.73 & 0.399 & 0.485 & 19.82 & 0.59 \\
FastEM~\cite{laroche2024fastem} & 0.289 & 0.727 & 25.08 & 0.69 & 0.354 & 0.612 & 22.23 & 0.68 \\
DMPlug~\cite{wang2024dmplug} & 0.263 & 0.643 & 22.49 & 0.86 & 0.481 & 0.312 & 13.45 & 0.70 \\
BIRD~\cite{chihaoui2024bird} & 0.353 & 0.501 & 18.75 & 0.74 & 0.505 & 0.307 & 14.28 & 0.58 \\
DCBD & \textbf{0.191} & \textbf{0.794} & \textbf{26.67} & \textbf{0.87} & \textbf{0.306} & \textbf{0.654} & \textbf{22.98} & \textbf{0.83} \\
DCBD, with reference kernel & 0.162 & 0.842 & 29.73 & 1.00 & 0.246 & 0.739 & 25.91 & 1.00 \\
\midrule
\multicolumn{9}{l}{\textit{Gaussian noise, $\sigma_y = 0.5$}} \\
BlindDPS~\cite{chung2023parallel} & 0.313 & 0.601 & 21.22 & \textbf{0.68} & \textbf{0.460} & 0.429 & 18.28 & \textbf{0.58} \\
GibbsDDRM~\cite{murata2023gibbsddrm} & 0.341 & 0.544 & 18.86 & 0.33 & 0.478 & 0.429 & 16.27 & 0.31 \\
FastEM~\cite{laroche2024fastem} & 0.350 & \textbf{0.666} & 22.38 & 0.43 & 0.464 & \textbf{0.528} & 20.03 & 0.37 \\
DCBD & \textbf{0.301} & 0.632 & \textbf{22.53} & 0.58 & 0.462 & 0.505 & \textbf{20.12} & 0.57 \\
DCBD, with reference kernel & 0.287 & 0.659 & 23.57 & 1.00 & 0.438 & 0.522 & 20.79 & 1.00 \\
\midrule
\multicolumn{9}{l}{\textit{Poisson noise, 100 photons}} \\
BlindDPS~\cite{chung2023parallel} & 0.242 & 0.681 & 23.71 & \textbf{0.84} & \textbf{0.364} & 0.520 & 20.10 & \textbf{0.76} \\
GibbsDDRM~\cite{murata2023gibbsddrm} & 0.337 & 0.563 & 20.92 & 0.57 & 0.514 & 0.313 & 15.76 & 0.42 \\
FastEM~\cite{laroche2024fastem} & 0.309 & 0.715 & 24.21 & 0.62 & 0.388 & 0.585 & 21.33 & 0.58 \\
DCBD & \textbf{0.237} & \textbf{0.763} & \textbf{25.69} & 0.82 & 0.380 & \textbf{0.595} & \textbf{21.76} & 0.73 \\
\midrule
\multicolumn{9}{l}{\textit{Poisson noise, 255 photons}} \\
BlindDPS~\cite{chung2023parallel} & 0.225 & 0.702 & 24.39 & 0.85 & \textbf{0.343} & 0.541 & 20.56 & \textbf{0.79} \\
GibbsDDRM~\cite{murata2023gibbsddrm} & 0.286 & 0.620 & 22.70 & 0.67 & 0.479 & 0.353 & 17.23 & 0.51 \\
FastEM~\cite{laroche2024fastem} & 0.294 & 0.726 & 24.78 & 0.66 & 0.371 & 0.599 & 21.73 & 0.63 \\
DCBD & \textbf{0.211} & \textbf{0.783} & \textbf{26.33} & \textbf{0.86} & \textbf{0.343} & \textbf{0.625} & \textbf{22.47} & \textbf{0.79} \\
\bottomrule
\end{tabular}
\end{table*}

\subsection{Setup}
\label{sec:protocol}
\paragraph{Benchmark.} We sample 100 test images ($256{\times}256$) each from FFHQ~\cite{karras2019ffhq} and ImageNet~\cite{russakovsky2015imagenet}. FFHQ uses nine kernels from three families, Gaussian blur (standard deviations of 1, 3 and 5 pixels), linear motion (lengths of 9, 21 and 41 pixels) and camera shake (three random trajectories~\cite{chung2023parallel}), and ImageNet uses one kernel per family. We generate measurements corrupted by either Gaussian or Poisson noise at varying noise levels and use the same measurements for all methods. We report PSNR, SSIM~\cite{wang2004ssim} and LPIPS~\cite{zhang2018lpips} (VGG), averaged over each dataset's kernels, and measure kernel accuracy by the maximum normalized cross-correlation (MNC) with the true kernel.

\paragraph{Implementation details.} The kernel prior is the diffusion model of BlindDPS~\cite{chung2023parallel}. The image schedule runs from $\sx = 100$ to $0.02$ with EDM spacing~\cite{karras2022edm}. Joint estimation uses one Tweedie step~\cite{efron2011tweedie} per image reference, and image refinement switches to one RK4 step of the probability-flow ODE below a per-dataset level $\bar\sigma$, with at most 100 image-network calls per run. All other settings are shared across datasets, kernels and noise levels. The image network runs in half precision, each kernel step is replayed from a captured CUDA graph, and runtimes are measured on one NVIDIA A10. Supplementary Sec.~S1 gives the full configuration and details.

\paragraph{Baselines.} We compare with BlindDPS~\cite{chung2023parallel}, GibbsDDRM~\cite{murata2023gibbsddrm}, Fast Diffusion EM (FastEM)~\cite{laroche2024fastem}, DMPlug~\cite{wang2024dmplug} and BIRD~\cite{chihaoui2024bird}, using their official code and released settings. All methods share the forward model and the image priors, the FFHQ model of DPS~\cite{chung2023dps} and the unconditional ImageNet model~\cite{dhariwal2021adm}, BlindDPS and \method share the kernel prior, and each measurement is restored once with a fixed seed. FastEM's kernel estimator is limited to a $33{\times}33$ support, and DMPlug uses its ES-WMV stopping rule for unknown noise. Under Poisson noise, no method receives the photon count, and GibbsDDRM and FastEM receive the white-noise-equivalent standard deviation of $y$. DMPlug and BIRD take 10--100$\times$ longer than \method per image, so we evaluate them at $\sy = 0.05$ and at 40 photons.
\subsection{Comparison with the state of the art}
\label{sec:main}

\begin{table}[t]
\centering
\caption{LPIPS and kernel accuracy (MNC) for each blur kernel under Gaussian noise, averaged over noise levels. \textbf{Bold}: best.}
\label{tab:kernels}
\scriptsize
\renewcommand{\arraystretch}{0.88}
\setlength{\tabcolsep}{1.2pt}
\resizebox{\columnwidth}{!}{%
\begin{tabular}{@{}l cccc@{}}
\toprule
LPIPS$\downarrow$\,/\,MNC$\uparrow$ & BlindDPS & GibbsDDRM & FastEM & DCBD \\
\midrule
\multicolumn{5}{l}{\textit{FFHQ}} \\
Gaussian, std 1 & 0.151\,/\,0.81 & 0.212\,/\,0.69 & 0.145\,/\,\textbf{0.88} & \textbf{0.139}\,/\,0.86 \\
Gaussian, std 3 & 0.216\,/\,0.92 & \textbf{0.208}\,/\,0.74 & 0.253\,/\,0.58 & 0.209\,/\,\textbf{0.96} \\
Gaussian, std 5 & 0.261\,/\,0.78 & 0.262\,/\,0.64 & 0.377\,/\,0.37 & \textbf{0.255}\,/\,\textbf{0.97} \\
Line, 9 px & 0.182\,/\,0.78 & 0.230\,/\,0.60 & \textbf{0.160}\,/\,\textbf{0.90} & 0.166\,/\,0.78 \\
Line, 21 px, 45$^\circ$ & 0.243\,/\,0.72 & 0.258\,/\,0.48 & \textbf{0.206}\,/\,\textbf{0.85} & 0.213\,/\,0.66 \\
Line, 41 px & 0.289\,/\,\textbf{0.83} & 0.283\,/\,0.70 & 0.443\,/\,0.55 & \textbf{0.252}\,/\,0.77 \\
Camera shake 1 & 0.283\,/\,\textbf{0.74} & \textbf{0.259}\,/\,0.52 & 0.430\,/\,0.37 & 0.291\,/\,0.66 \\
Camera shake 2 & 0.255\,/\,\textbf{0.85} & 0.248\,/\,0.64 & 0.300\,/\,0.60 & \textbf{0.234}\,/\,0.80 \\
Strong camera shake & 0.327\,/\,\textbf{0.79} & \textbf{0.304}\,/\,0.52 & 0.538\,/\,0.30 & 0.306\,/\,0.68 \\
\midrule
\multicolumn{5}{l}{\textit{ImageNet}} \\
Gaussian, std 3 & 0.328\,/\,0.89 & 0.355\,/\,0.72 & 0.353\,/\,0.59 & \textbf{0.319}\,/\,\textbf{0.95} \\
Line, 21 px, 45$^\circ$ & 0.364\,/\,0.66 & 0.441\,/\,0.40 & \textbf{0.324}\,/\,\textbf{0.76} & 0.338\,/\,0.69 \\
Camera shake & \textbf{0.427}\,/\,\textbf{0.65} & 0.465\,/\,0.41 & 0.502\,/\,0.33 & 0.443\,/\,0.58 \\
\bottomrule
\end{tabular}%
}
\end{table}

\begin{figure*}[t]
\centering
\includegraphics[width=0.85\linewidth]{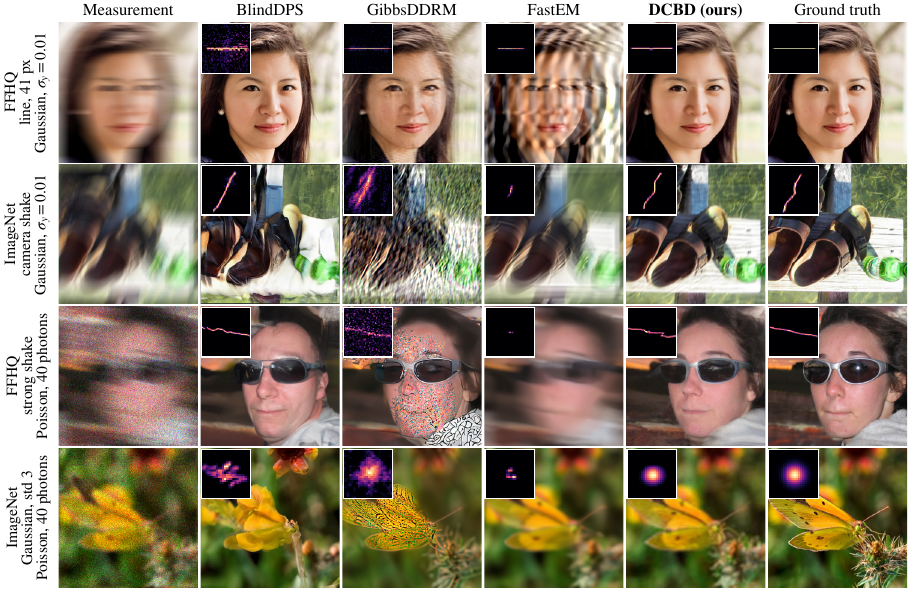}
\caption{\textbf{Qualitative comparison.} \method recovers linear-motion, camera-shake and Gaussian kernels under both Gaussian and Poisson noise, and its reconstructions stay sharp. Kernel errors of the baselines leave ghosting, ringing or residual blur.}
\label{fig:qual}
\end{figure*}

\paragraph{Quantitative results.} As shown in \cref{tab:main}, \method improves perceptual quality and reconstruction fidelity under both Gaussian and Poisson noise using the same sampler. At $\sy = 0.05$, it achieves the best LPIPS, SSIM, and PSNR on both datasets, as well as the best or joint-best kernel MNC. As the noise level increases and the SNR decreases substantially, \method maintains the best PSNR on both datasets and the best perceptual quality on FFHQ. Additional results in supplementary Tab.~S5 show that \method achieves the best image quality metrics on both datasets when averaged across all noise levels, and the best PSNR at every noise level among all compared methods. Providing the ground-truth kernel further improves reconstruction quality, as expected; the gap between these results and those obtained in the blind setting reflects the impact of kernel estimation error. These results demonstrate the robustness of \method across noise types and levels, while highlighting the importance of accurate kernel estimation.

\paragraph{Qualitative results.} Results and comparison in \cref{fig:qual} show that accurate recovery of the blur structure enables sharp image reconstruction under both Gaussian and Poisson noise. The kernel estimates produced by \method closely match the ground-truth kernels shown in the insets, and its reconstructions are free of ringing. In contrast, kernel estimation errors in the baselines lead to visible reconstruction artifacts. BlindDPS produces fragmented kernels that result in ghosting, while GibbsDDRM introduces ringing and speckle artifacts that degrade its reconstructions under Poisson noise. FastEM fails to recover the long linear motion kernel, and its point-like kernel estimates under Poisson noise leave substantial residual blur. Additional qualitative examples are provided in supplementary Secs.~S2 and~S4.

\begin{figure*}[t]
\centering
\includegraphics[width=0.85\linewidth]{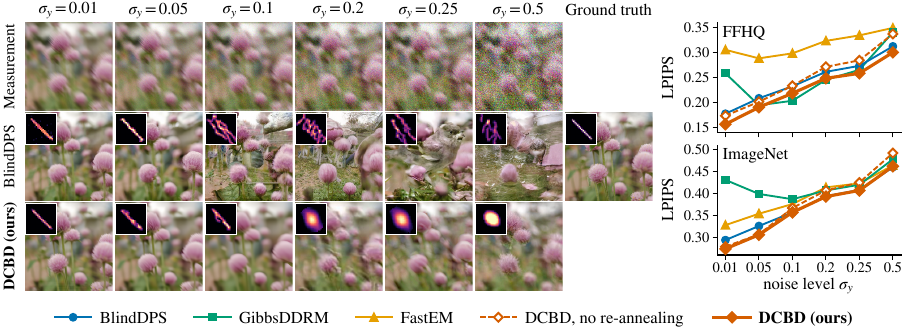}
\caption{\textbf{Qualitative results across Gaussian noise levels.} Left: measurements and BlindDPS and \method results for one ImageNet image with linear-motion blur at each noise level, with estimated kernels as insets. Right: LPIPS at each noise level, averaged over each dataset's kernels.}
\label{fig:noise}
\end{figure*}

\paragraph{Kernel coverage.} \Cref{tab:kernels} shows that a single configuration of \method handles both broad Gaussian kernels and thin motion trajectories. Across all kernels in the Gaussian-noise benchmark, its noise-averaged LPIPS remains close to the best result, with the smallest worst-case gap among the compared methods. Baselines excel on individual kernels but degrade on others: FastEM performs best on short and medium linear motion but struggles with the 41-pixel line and the larger camera-shake kernels, which exceed its support, while GibbsDDRM underperforms on the narrowest Gaussian blur. \method achieves the best LPIPS on the longest line and the highest kernel MNC on broad Gaussian blur, whereas BlindDPS and FastEM attain higher MNC on linear motion and camera shake.

\paragraph{Gaussian noise.} \Cref{fig:noise} shows LPIPS across Gaussian noise levels, averaged over each dataset's kernels. \method achieves the best or near-best LPIPS at every level, outperforming BlindDPS throughout on FFHQ and matching it on ImageNet for $\sy \geq 0.1$. Re-annealing the image schedule for refinement is key to this robustness. Without re-annealing, retaining the original image schedule after kernel freezing yields worse LPIPS than BlindDPS for $\sy \geq 0.1$ on both datasets. Re-annealing improves LPIPS at every level, with the largest gains at the highest noise levels, where measurements provide the weakest constraints. In the ImageNet example on the left, \method maintains compact kernel estimates and clean reconstructions as noise increases. Additional results are provided in the supplementary material.

\paragraph{Poisson noise.} \Cref{tab:main} shows that \method handles Poisson noise using the same sampler, Gaussian likelihood, and measurement-based noise estimate. At 100 and 255 photons, it achieves the best SSIM and PSNR on both datasets and the best FFHQ LPIPS; BlindDPS's small leads in ImageNet LPIPS and kernel MNC at 100 photons disappear at 255 photons. Its PSNR leads on both datasets and FFHQ LPIPS lead persist down to 10 photons, although BlindDPS estimates more accurate kernels in this photon-limited regime~\cite{sanghvi2022photon}. These results indicate that the Gaussian likelihood remains effective under shot noise. On a ten-image subset of each Poisson setting, its image update also outperforms one Richardson--Lucy step~\cite{richardson1972bayesian,lucy1974iterative} per level with both estimated and reference kernels, indicating an advantage beyond kernel estimation. Further results and update comparisons appear in supplementary Tabs.~S1 and~S8.

\begin{figure*}[t]
\centering
\includegraphics[width=0.91\linewidth]{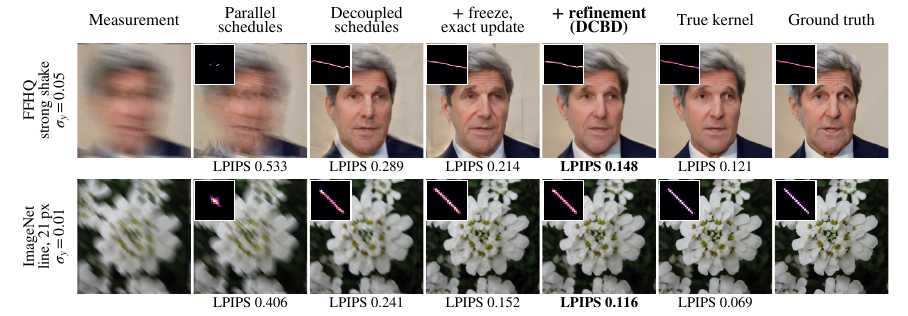}
\caption{\textbf{Ablation of \method.} From left to right, each column adds one component: decoupled schedules in place of parallel schedules, kernel freezing with exact image updates, and image refinement with the frozen kernel, which gives \method. The true-kernel result is shown for reference. LPIPS below each result, estimated kernels as insets.}
\label{fig:ablation}
\end{figure*}
\begin{table}[t]
\centering
\caption{NFE (image-network forward calls), backpropagation through the network and runtime per image (s) on FFHQ / ImageNet. \textbf{Bold}: fastest.}
\label{tab:cost}
\footnotesize
\setlength{\tabcolsep}{2.4pt}
\begin{tabular}{l c c c c}
\toprule
& & & \multicolumn{2}{c}{Time (s), FFHQ / ImageNet} \\
\cmidrule(lr){4-5}
Method & NFE & Backprop & Batch 1 & Batch 10 \\
\midrule
BlindDPS & 1{,}000 & \checkmark & 98.4 / 292.0 & -- \\
GibbsDDRM & 310 & $\times$ & 101.0 / 126.5 & 26.2 / 53.4 \\
FastEM & 100 & \checkmark & 8.1 / 27.6 & -- \\
DMPlug & 7{,}700 & \checkmark & 682 / -- & -- \\
BIRD & 2{,}000 & $\times$ & 70 / -- & -- \\
\midrule
DCBD & 100 & $\times$ & \textbf{5.7 / 11.4} & \textbf{2.6 / 7.8} \\
\bottomrule
\end{tabular}
\end{table}

\paragraph{Efficiency.} \method is the fastest method on both datasets in \cref{tab:cost}, achieving a \NspeedBdps$\times$ speedup over BlindDPS at batch size~1. This efficiency comes from using only forward network evaluations to obtain denoised references and explicit Fourier-domain updates for measurement fitting. In contrast, BlindDPS, FastEM, and DMPlug require backpropagation through the network, while GibbsDDRM incurs additional Langevin sampling costs. Re-annealing the image schedule improves reconstruction quality without increasing runtime. Warm-started refinement and half-precision image-network inference further reduce computational overhead, contributing to a \NspeedPlain$\times$ speedup over an unoptimized implementation that runs joint estimation and refinement separately. The reported NFE counts the maximum number of image-network calls. Fewer image-network calls are needed at higher noise levels, while each run also includes a small number of forward evaluations of the low-resolution kernel network to estimate the blur kernel.

\subsection{Ablation studies}
\label{sec:analysis}

\begin{table}[t]
\centering
\caption{Schedule design comparison at the same NFE. \textbf{Bold}: best.}
\label{tab:clock}
\small
\setlength{\tabcolsep}{2.6pt}
\begin{tabular}{l ccc cc}
\toprule
& \multicolumn{4}{c}{LPIPS$\downarrow$} & MNC$\uparrow$ \\
\cmidrule(lr){2-5} \cmidrule(lr){6-6}
Schedules & Gauss. & Line & Shake & All & All \\
\midrule
Parallel & 0.292 & 0.338 & 0.415 & 0.348 & 0.70 \\
Decoupled (DCBD) & \textbf{0.285} & \textbf{0.311} & \textbf{0.374} & \textbf{0.323} & \textbf{0.76} \\
\bottomrule
\end{tabular}
\end{table}

\paragraph{Decoupled schedules.} \Cref{tab:clock} compares decoupled schedules with a parallel schedule that advances the image and kernel together without restarting the kernel schedule, as in parallel posterior sampling~\cite{chung2023parallel}. Both configurations use the same NFE and omit kernel freezing and image re-annealing. Decoupled schedules improve reconstruction quality and kernel accuracy, with gains on linear-motion and camera-shake kernels, whose thin structures become identifiable only as fine image details emerge. \Cref{fig:ablation} illustrates the effects of adding each component in turn. The parallel sampler converges to an incorrect kernel and leaves residual blur, whereas decoupled schedules recover the kernel's shape.

\begin{table}[t]
\centering
\caption{Cumulative ablation of the image update on FFHQ and ImageNet.}
\label{tab:imagestep}
\footnotesize
\setlength{\tabcolsep}{1.4pt}
\resizebox{\columnwidth}{!}{%
\begin{tabular}{@{}l ccc ccc@{}}
\toprule
& \multicolumn{3}{c}{FFHQ} & \multicolumn{3}{c}{ImageNet} \\
\cmidrule(lr){2-4} \cmidrule(lr){5-7}
Image step & LPIPS$\downarrow$ & SSIM$\uparrow$ & PSNR$\uparrow$ & LPIPS$\downarrow$ & SSIM$\uparrow$ & PSNR$\uparrow$ \\
\midrule
Langevin chain & 0.266 & 0.668 & 24.01 & 0.398 & 0.530 & 21.14 \\
+ exact after freeze & 0.251 & 0.705 & 24.22 & 0.380 & 0.580 & 21.36 \\
+ image refinement & 0.232 & 0.729 & 25.25 & 0.360 & 0.589 & 21.85 \\
+ warm start & 0.230 & 0.730 & 25.22 & 0.356 & 0.593 & 21.90 \\
DCBD & 0.229 & 0.732 & 25.45 & 0.366 & 0.588 & 21.86 \\
\midrule
\shortstack[l]{With reference kernel,\\\quad Langevin} & 0.248 & 0.699 & 25.76 & 0.367 & 0.574 & 22.60 \\
\shortstack[l]{With reference kernel,\\\quad exact} & 0.203 & 0.772 & 27.64 & 0.308 & 0.659 & 24.22 \\
\bottomrule
\end{tabular}%
}
\end{table}

\paragraph{Exact image update and refinement.} \Cref{tab:imagestep} evaluates cumulative changes from the Langevin image chain to \method on the Gaussian-noise benchmark. With the kernel fixed, the exact update improves every metric, with larger gains under the ground-truth kernel, demonstrating the benefit of the update itself. Re-annealing the image schedule further improves all metrics by revisiting coarse image structure formed during joint estimation. Restricting exact updates to levels after kernel freezing removes \NattrExact\% of this gain. The remaining configurations add efficiency settings while largely preserving reconstruction quality. Additional results appear in supplementary Tab.~S6.

\section{Conclusion}
\label{sec:conclusion}

We introduced Dual-DeCoupled Blind Deconvolution (\method), which combines complementary image and kernel diffusion priors through independent schedules and coordinated updates. Recognizing that the two unknowns become identifiable at different noise levels, \method leverages emerging image detail for kernel estimation, marginalizes image uncertainty during kernel updates, and refines the image with exact updates after kernel freezing. Experiments on FFHQ and ImageNet demonstrate high-quality image restoration under Gaussian, linear-motion, and camera-shake blur across a wide range of Gaussian noise levels, at reduced computational cost. The sampler also handles Poisson measurements without modification. These findings highlight how coordinating distinct diffusion priors according to the information available to each unknown enables accurate and efficient blind deconvolution.

\label{page:main-end} 
\clearpage 
\section*{LLM Usage Statement}
\label{sec:llm_statement}
We used Claude (Anthropic) and OpenAI Codex to assist with code development, experimental analysis and the writing and editing of this paper. The authors reviewed all generated content and take full responsibility for the paper.
{
    \small
    \bibliographystyle{ieeenat_fullname}
    \bibliography{main}
}


\end{document}


\renewcommand{\thetable}{S\arabic{table}}
\renewcommand{\thefigure}{S\arabic{figure}}
\renewcommand{\thesection}{S\arabic{section}}
\renewcommand{\theequation}{S\arabic{equation}}
\renewcommand{\thealgorithm}{S\arabic{algorithm}}
\maketitle
\suppressfloats[t]   
\raggedbottom       

\section{Method details}
\label{sec:supp_method}

\subsection{Clean updates in Fourier space}
\label{sec:supp_freq}

\paragraph{Reference error.} Under a unitary Fourier transform, each noisy coefficient $X_s$ has noise variance $s^2$. With Gaussian prior variance $P_X$, the posterior mean and variance are
\begin{equation}
\hat X_0 = \frac{P_X}{P_X + s^2}\, X_s, \qquad
E_s = \Big(\frac{1}{P_X} + \frac{1}{s^2}\Big)^{-1} = \frac{s^2 P_X}{P_X + s^2},
\label{eq:supp_err}
\end{equation}
The variance $E_s$ gives the reference error spectrum in Eq.~(8) of the main paper.

\paragraph{Collapsed kernel posterior.} Equation~(6) gives $X_0 = \hat X_0 + E$ with Gaussian error $E \sim \mathcal{N}(0, R)$ independent across frequencies. The measurement model in Eq.~(2) becomes
\begin{equation}
Y = K \hat X_0 + K E + N,
\label{eq:supp_y}
\end{equation}
The reference error $KE$ and measurement noise $N$ are independent. Their variances sum to $\sy^2 + |K|^2 R$, giving the marginal likelihood in Eq.~(9).

\paragraph{Reference-error estimate for the kernel update.} At frequencies where $\hat X_0$ is near zero, matching the measurement variance gives $|K|^2 R \approx |K_{\mathrm{true}}|^2 E_{\sx}$. Overestimating $R$ therefore attenuates the fitted kernel magnitude. We use $R = E_{r_x}$ with $r_x = 0.35\,\sx$, following DAPS~\cite{zhang2025daps}. Both $E_{r_x}$ and $E_{\sx}$ approach $P_X$ at high frequencies.

\paragraph{Kernel energy and gradient.} The negative log of the marginal likelihood in Eq.~(9), up to an additive constant, is
\begin{equation}
\mathcal{E}(v_0) = \sum_f \left[
\frac{|Y - K \hat X_0|^2}{2\,d} + \frac{1}{2}\log d
\right],
\label{eq:kenergy}
\end{equation}
where $d = \sy^2 + |K|^2 R$ is the predicted variance at frequency $f$ and the sum over color channels is implicit. Differentiating the summand with respect to the conjugate $\bar K(f)$ gives
\begin{equation}
\frac{\partial \mathcal{E}}{\partial \bar K} = \frac{(K \hat X_0 - Y)\,\overline{\hat X_0}}{2d}
+ \frac{R K}{2d}\Big(1 - \frac{|Y - K \hat X_0|^2}{d}\Big).
\label{eq:kgrad}
\end{equation}
The chain rule through the Fourier transform and decoder gives $\nabla_{v_0}\mathcal{E}$ in Eq.~(10).

\paragraph{Truncated Landweber image updates.} During joint estimation, the deterministic image update starts at $\hat x_0$ and takes gradient steps on $\|k \cconv x - y\|^2 / (2\tau^2)$, with likelihood scale $\tau$. Where $K \ne 0$, the truncated Landweber iterate~\cite{landweber1951iteration} after $n$ steps of size $\eta$ is
\begin{equation}
X_n = \hat X_0 + \big[1 - (1 - \eta|K|^2/\tau^2)^n\big]\,(Y/K - \hat X_0).
\label{eq:landweber}
\end{equation}
The factor $1 - (1 - \eta|K|^2/\tau^2)^n$ sets the fraction of the data correction applied at each frequency. When $K = 0$, the update retains $\hat X_0$.

\paragraph{Matched re-noising.} A conditional draw adds independent noise of variance $\Sigma(f)$ to the mean in Eq.~(11), which already has error variance $\Sigma(f)$. Re-noising such a draw would use $2\Sigma(f)$ in Eq.~(12).

\subsection{Sampler configuration}
\label{sec:supp_config}

The decoder maps the state $v$ to a nonnegative, unit-sum kernel via
\begin{equation}
k = \mathcal{D}(v) = m \Big/ \textstyle\sum m, \qquad m = \max\big(\tfrac{v+1}{2} - \delta, 0\big),
\label{eq:supp_decoder}
\end{equation}
The dead-zone threshold $\delta = 0.05$ suppresses small background values. We center the kernel by translating its center of mass to the canvas center and translate the image by the opposite offset to preserve their circular convolution.

\paragraph{Joint estimation.} The image schedule has 42 levels for FFHQ and 39 for ImageNet. The kernel schedule has 25 levels on each side of its restart, giving 91 and 88 scheduled events, respectively. For $\sx > 1$, the kernel chain takes 200 Langevin steps per event with anchor scale $r_k = 2\sk$ and likelihood standard deviation $\max(\hat\sigma_y, 0.1)$. At $\sx \le 1$, it takes 50 steps with $r_k = \sk$ and likelihood scale $\hat\sigma_y$. We divide a linearly decaying factor starting at 0.5 by the sum of the anchor precision and the leading Gauss--Newton curvature, estimated with two power iterations. Each Langevin step uses two small FFTs and requires no network evaluations.

\paragraph{Freezing rule.} After the restart, \method freezes the kernel at the first event where
\begin{equation}
\sx \le \max(0.25,\; 2\sy).
\label{eq:freeze}
\end{equation}
The threshold uses the measurement-based estimate $\hat\sigma_y$ at inference. Image refinement with the frozen kernel uses 25 levels on FFHQ and 23 on ImageNet. It switches from Tweedie to ODE references below $\bar\sigma = 1$ on FFHQ and $\bar\sigma = 2$ on ImageNet.

\section{Poisson noise}
\label{sec:supp_poisson}

\paragraph{Benchmark conventions.} We score 100 test images per kernel and noise setting. Benchmark tables weight setting means equally across kernels (nine for FFHQ and three for ImageNet) and across noise levels where indicated. GibbsDDRM's ImageNet means omit the same five images per setting due to divergence under both noise models. PSNR is in decibels. MNC is the maximum normalized cross-correlation with the true kernel over integer shifts. Bold marks the leading blind scores. The measurement is the blurred, noisy input.

\paragraph{Photon-count sweep.} We reuse the Gaussian benchmark images and kernels, sample $c \sim \mathrm{Poisson}\big(s\,(k \cconv x + 1)/2\big)$ independently at each pixel, and set $y = 2c/s - 1$. A white pixel receives $s$ photons on average. All methods run without access to $s$. GibbsDDRM and FastEM receive the white-noise-equivalent standard deviation of $y$, and \method estimates it from the measurement.
\begin{table}[!ht]
\centering
\caption{LPIPS and PSNR on FFHQ and ImageNet at each Poisson photon count.}
\label{tab:poisson_photons}
\footnotesize
\setlength{\tabcolsep}{3.0pt}
\begin{tabular}{l ccccc ccccc}
\toprule
& \multicolumn{5}{c}{FFHQ, photons} & \multicolumn{5}{c}{ImageNet, photons} \\
\cmidrule(lr){2-6} \cmidrule(lr){7-11}
Method & 10 & 20 & 40 & 100 & 255 & 10 & 20 & 40 & 100 & 255 \\
\midrule
\multicolumn{11}{l}{\textit{LPIPS$\downarrow$}} \\
BlindDPS~\cite{chung2023parallel} & 0.301 & 0.281 & 0.264 & 0.242 & 0.225 & \textbf{0.441} & \textbf{0.416} & \textbf{0.394} & \textbf{0.364} & \textbf{0.343} \\
GibbsDDRM~\cite{murata2023gibbsddrm} & 0.460 & 0.425 & 0.387 & 0.337 & 0.286 & 0.589 & 0.567 & 0.547 & 0.514 & 0.479 \\
FastEM~\cite{laroche2024fastem} & 0.350 & 0.341 & 0.328 & 0.309 & 0.294 & 0.453 & 0.436 & 0.413 & 0.388 & 0.371 \\
DCBD & \textbf{0.290} & \textbf{0.269} & \textbf{0.251} & \textbf{0.237} & \textbf{0.211} & 0.445 & 0.424 & 0.400 & 0.380 & \textbf{0.343} \\
\midrule
\multicolumn{11}{l}{\textit{PSNR$\uparrow$}} \\
BlindDPS~\cite{chung2023parallel} & 21.67 & 22.29 & 22.96 & 23.71 & 24.39 & 18.52 & 19.16 & 19.56 & 20.10 & 20.56 \\
GibbsDDRM~\cite{murata2023gibbsddrm} & 17.40 & 18.38 & 19.45 & 20.92 & 22.70 & 13.81 & 14.18 & 14.68 & 15.76 & 17.23 \\
FastEM~\cite{laroche2024fastem} & 22.59 & 23.12 & 23.62 & 24.21 & 24.78 & 20.16 & 20.50 & 20.88 & 21.33 & 21.73 \\
DCBD & \textbf{23.02} & \textbf{23.81} & \textbf{24.46} & \textbf{25.69} & \textbf{26.33} & \textbf{20.39} & \textbf{20.72} & \textbf{21.12} & \textbf{21.76} & \textbf{22.47} \\
\bottomrule
\end{tabular}
\end{table}

\method leads in PSNR on both datasets at all five tested counts (\cref{tab:poisson_photons}), reaching 23.02\,dB on FFHQ and 20.39\,dB on ImageNet at 10 photons. On ImageNet, BlindDPS leads in LPIPS through 100 photons. Both methods score 0.343 at 255 photons.

\paragraph{Comparison at 40 photons.} DMPlug and BIRD were evaluated at this photon count and at $\sy = 0.05$ in the Gaussian benchmark. At 40 photons, FastEM has the highest SSIM and \method has the highest PSNR on both datasets (\cref{tab:poisson40}). On ImageNet, the PSNR of GibbsDDRM, DMPlug, and BIRD falls below the noisy input's 17.02\,dB.
\begin{table}[!ht]
\centering
\caption{LPIPS, SSIM, and PSNR at 40 photons. Rows compare the measurement and all six methods.}
\label{tab:poisson40}
\small
\setlength{\tabcolsep}{2.6pt}
\begin{tabular}{l ccc ccc}
\toprule
& \multicolumn{3}{c}{FFHQ (9 kernels)} & \multicolumn{3}{c}{ImageNet (3 kernels)} \\
\cmidrule(lr){2-4} \cmidrule(lr){5-7}
Method & LPIPS$\downarrow$ & SSIM$\uparrow$ & PSNR$\uparrow$ & LPIPS$\downarrow$ & SSIM$\uparrow$ & PSNR$\uparrow$ \\
\midrule
\textcolor{gray}{Measurement} & 0.615 & 0.183 & 17.90 & 0.592 & 0.188 & 17.02 \\
\midrule
BlindDPS~\cite{chung2023parallel} & 0.264 & 0.658 & 22.96 & \textbf{0.394} & 0.491 & 19.56 \\
GibbsDDRM~\cite{murata2023gibbsddrm} & 0.387 & 0.515 & 19.45 & 0.547 & 0.288 & 14.68 \\
FastEM~\cite{laroche2024fastem} & 0.328 & \textbf{0.703} & 23.62 & 0.413 & \textbf{0.568} & 20.88 \\
DMPlug~\cite{wang2024dmplug} & 0.366 & 0.466 & 20.20 & 0.519 & 0.263 & 12.69 \\
BIRD~\cite{chihaoui2024bird} & 0.367 & 0.477 & 18.73 & 0.503 & 0.307 & 14.30 \\
DCBD & \textbf{0.251} & 0.687 & \textbf{24.46} & 0.400 & 0.542 & \textbf{21.12} \\
\bottomrule
\end{tabular}
\end{table}

\begin{figure}[!htp]
\centering
\includegraphics[width=\linewidth]{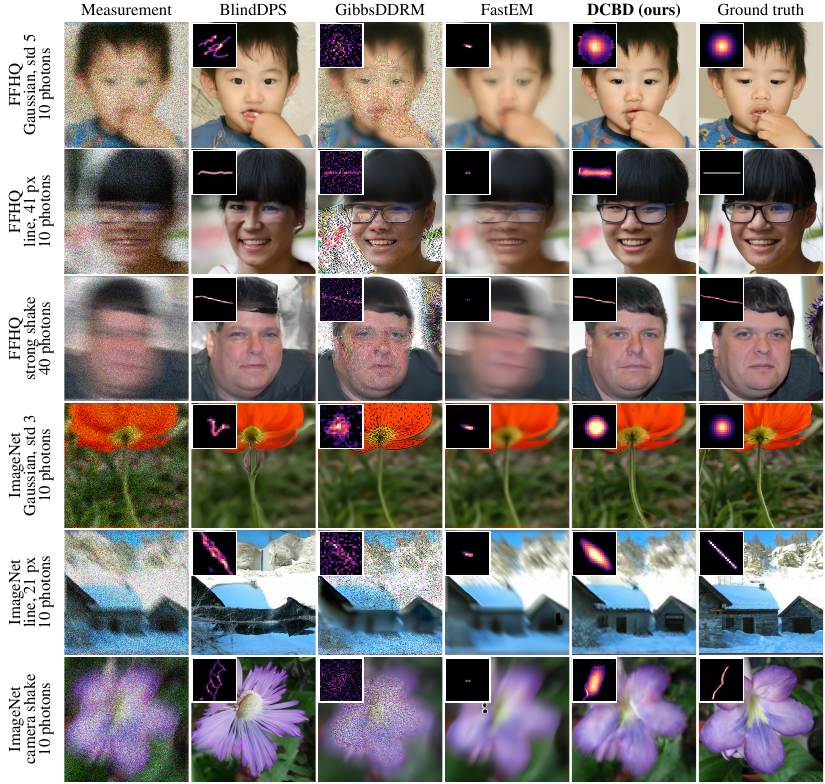}
\caption{\textbf{Reconstructions at 10 and 40 photons.} Rows identify the dataset, blur kernel, and photon count. Columns show the measurement, four methods, and ground truth.}
\label{fig:supp_poisson}
\end{figure}

\Cref{fig:supp_poisson} shows one example per dataset and kernel family. Among cases with \method LPIPS at or below its setting median, we select the largest lead over the best baseline.

\FloatBarrier
\section{Additional quantitative results}
\label{sec:supp_quant}

\subsection{Comparison with the baselines}
\label{sec:supp_comparison}

\paragraph{Gaussian noise sweep.} \Cref{tab:noise} reports the LPIPS values plotted in Fig.~3. To isolate re-annealing, the control keeps the original image schedule and uses exact updates after kernel freezing. Re-annealing lowers LPIPS at every tested level on both datasets. At $\sy = 0.5$, LPIPS falls from 0.338 to 0.301 on FFHQ and from 0.492 to 0.462 on ImageNet.

Across the six Gaussian noise levels, mean LPIPS differences (\method minus BlindDPS) are \NdBdpsF{} on FFHQ (95\% CI [\NdBdpsLoF, \NdBdpsHiF]) and \NdBdpsI{} on ImageNet (95\% CI [\NdBdpsLoI, \NdBdpsHiI]). \method leads BlindDPS at all six levels on FFHQ. On ImageNet the difference is at most 0.002 in absolute value for $\sy \ge 0.1$.

\paragraph{Comparison at $\sy = 0.05$.} \Cref{tab:sigma005} compares all six methods with the noisy input. FastEM and BIRD use their released $33\times33$ and $41\times41$ kernel supports, respectively, and DMPlug uses its ES-WMV stopping rule. On ImageNet, \method reaches 22.98\,dB, while GibbsDDRM, DMPlug, and BIRD fall below the input's 19.98\,dB.

\paragraph{Kernel accuracy across noise levels.} \Cref{tab:full} extends the comparison to all tested Gaussian levels and photon counts. Under Gaussian noise on FFHQ, \method leads in mean LPIPS, SSIM, and PSNR, while BlindDPS has slightly higher mean kernel MNC (0.80 versus 0.79). Using the true kernel in \method's image update raises mean PSNR from 25.45 to 27.64\,dB on FFHQ and from 21.86 to 24.22\,dB on ImageNet.

\begin{table*}[!ht]
\centering
\caption{LPIPS across Gaussian noise levels on FFHQ and ImageNet. Columns give the measurement noise standard deviation $\sy$.}
\label{tab:noise}
\small
\setlength{\tabcolsep}{3.2pt}
\begin{tabular}{l cccccc cccccc}
\toprule
& \multicolumn{6}{c}{FFHQ, noise level $\sigma_y$} & \multicolumn{6}{c}{ImageNet, noise level $\sigma_y$} \\
\cmidrule(lr){2-7} \cmidrule(lr){8-13}
LPIPS$\downarrow$ & 0.01 & 0.05 & 0.1 & 0.2 & 0.25 & 0.5 & 0.01 & 0.05 & 0.1 & 0.2 & 0.25 & 0.5 \\
\midrule
BlindDPS & 0.178 & 0.209 & 0.233 & 0.262 & 0.274 & 0.313 & 0.294 & 0.326 & \textbf{0.357} & 0.394 & 0.408 & \textbf{0.460} \\
GibbsDDRM & 0.259 & 0.195 & \textbf{0.204} & \textbf{0.246} & 0.266 & 0.341 & 0.431 & 0.399 & 0.387 & 0.407 & 0.420 & 0.478 \\
FastEM & 0.306 & 0.289 & 0.299 & 0.324 & 0.335 & 0.350 & 0.328 & 0.354 & 0.376 & 0.414 & 0.423 & 0.464 \\
\shortstack[l]{DCBD, without\\image re-annealing} & 0.174 & 0.202 & 0.234 & 0.272 & 0.285 & 0.338 & 0.279 & 0.307 & 0.367 & 0.407 & 0.425 & 0.492 \\
DCBD & \textbf{0.157} & \textbf{0.191} & 0.219 & 0.249 & \textbf{0.259} & \textbf{0.301} & \textbf{0.274} & \textbf{0.306} & \textbf{0.357} & \textbf{0.393} & \textbf{0.407} & 0.462 \\
\bottomrule
\end{tabular}
\end{table*}

\begin{table}[!ht]
\centering
\caption{LPIPS, SSIM, and PSNR at Gaussian noise level $\sy = 0.05$. Rows compare the measurement and all six methods.}
\label{tab:sigma005}
\small
\setlength{\tabcolsep}{2.6pt}
\begin{tabular}{l ccc ccc}
\toprule
& \multicolumn{3}{c}{FFHQ (9 kernels)} & \multicolumn{3}{c}{ImageNet (3 kernels)} \\
\cmidrule(lr){2-4} \cmidrule(lr){5-7}
Method & LPIPS$\downarrow$ & SSIM$\uparrow$ & PSNR$\uparrow$ & LPIPS$\downarrow$ & SSIM$\uparrow$ & PSNR$\uparrow$ \\
\midrule
\textcolor{gray}{Measurement} & 0.445 & 0.534 & 22.41 & 0.472 & 0.434 & 19.98 \\
\midrule
BlindDPS~\cite{chung2023parallel} & 0.209 & 0.719 & 24.99 & 0.326 & 0.562 & 20.95 \\
GibbsDDRM~\cite{murata2023gibbsddrm} & 0.195 & 0.747 & 25.42 & 0.399 & 0.485 & 19.82 \\
FastEM~\cite{laroche2024fastem} & 0.289 & 0.727 & 25.08 & 0.354 & 0.612 & 22.23 \\
DMPlug~\cite{wang2024dmplug} & 0.263 & 0.643 & 22.49 & 0.481 & 0.312 & 13.45 \\
BIRD~\cite{chihaoui2024bird} & 0.353 & 0.501 & 18.75 & 0.505 & 0.307 & 14.28 \\
DCBD & \textbf{0.191} & \textbf{0.794} & \textbf{26.67} & \textbf{0.306} & \textbf{0.654} & \textbf{22.98} \\
\bottomrule
\end{tabular}
\end{table}

\begingroup
\renewcommand{\arraystretch}{0.95}
\begin{table}[p]
\centering
\caption{Image and kernel scores across Gaussian noise levels and Poisson photon counts. The Gaussian summary pools all six noise levels. The reference-kernel row uses the true kernel in \method's image update.}
\label{tab:full}
\scriptsize
\setlength{\tabcolsep}{4pt}
\begin{tabular}{l cccc cccc}
\toprule
& \multicolumn{4}{c}{FFHQ} & \multicolumn{4}{c}{ImageNet} \\
\cmidrule(lr){2-5} \cmidrule(lr){6-9}
Method & LPIPS$\downarrow$ & SSIM$\uparrow$ & PSNR$\uparrow$ & MNC$\uparrow$ & LPIPS$\downarrow$ & SSIM$\uparrow$ & PSNR$\uparrow$ & MNC$\uparrow$ \\
\midrule
\multicolumn{9}{l}{\textit{Gaussian noise, $\sigma_y = 0.01$}} \\
BlindDPS~\cite{chung2023parallel} & 0.178 & 0.758 & 26.31 & 0.84 & 0.294 & 0.599 & 21.83 & 0.82 \\
GibbsDDRM~\cite{murata2023gibbsddrm} & 0.259 & 0.705 & 25.26 & 0.74 & 0.431 & 0.437 & 19.26 & 0.61 \\
FastEM~\cite{laroche2024fastem} & 0.306 & 0.710 & 25.24 & 0.74 & 0.328 & 0.639 & 23.11 & 0.73 \\
DCBD & \textbf{0.157} & \textbf{0.827} & \textbf{28.71} & \textbf{0.90} & \textbf{0.274} & \textbf{0.673} & \textbf{23.80} & \textbf{0.84} \\
\midrule
\multicolumn{9}{l}{\textit{Gaussian noise, $\sigma_y = 0.05$}} \\
BlindDPS~\cite{chung2023parallel} & 0.209 & 0.719 & 24.99 & \textbf{0.87} & 0.326 & 0.562 & 20.95 & 0.82 \\
GibbsDDRM~\cite{murata2023gibbsddrm} & 0.195 & 0.747 & 25.42 & 0.73 & 0.399 & 0.485 & 19.82 & 0.59 \\
FastEM~\cite{laroche2024fastem} & 0.289 & 0.727 & 25.08 & 0.69 & 0.354 & 0.612 & 22.23 & 0.68 \\
DMPlug~\cite{wang2024dmplug} & 0.263 & 0.643 & 22.49 & 0.86 & 0.481 & 0.312 & 13.45 & 0.70 \\
BIRD~\cite{chihaoui2024bird} & 0.353 & 0.501 & 18.75 & 0.74 & 0.505 & 0.307 & 14.28 & 0.58 \\
DCBD & \textbf{0.191} & \textbf{0.794} & \textbf{26.67} & \textbf{0.87} & \textbf{0.306} & \textbf{0.654} & \textbf{22.98} & \textbf{0.83} \\
\midrule
\multicolumn{9}{l}{\textit{Gaussian noise, $\sigma_y = 0.1$}} \\
BlindDPS~\cite{chung2023parallel} & 0.233 & 0.691 & 24.07 & 0.84 & \textbf{0.357} & 0.527 & 20.28 & \textbf{0.78} \\
GibbsDDRM~\cite{murata2023gibbsddrm} & \textbf{0.204} & 0.725 & 24.64 & 0.71 & 0.387 & 0.497 & 19.88 & 0.58 \\
FastEM~\cite{laroche2024fastem} & 0.299 & 0.722 & 24.54 & 0.64 & 0.376 & 0.597 & 21.64 & 0.61 \\
DCBD & 0.219 & \textbf{0.777} & \textbf{26.22} & \textbf{0.87} & \textbf{0.357} & \textbf{0.612} & \textbf{22.20} & \textbf{0.78} \\
\midrule
\multicolumn{9}{l}{\textit{Gaussian noise, $\sigma_y = 0.2$}} \\
BlindDPS~\cite{chung2023parallel} & 0.262 & 0.659 & 23.00 & \textbf{0.80} & 0.394 & 0.487 & 19.50 & 0.71 \\
GibbsDDRM~\cite{murata2023gibbsddrm} & \textbf{0.246} & 0.659 & 22.50 & 0.62 & 0.407 & 0.465 & 18.57 & 0.50 \\
FastEM~\cite{laroche2024fastem} & 0.324 & \textbf{0.704} & 23.69 & 0.56 & 0.414 & \textbf{0.565} & 20.81 & 0.49 \\
DCBD & 0.249 & 0.687 & \textbf{24.47} & 0.78 & \textbf{0.393} & 0.547 & \textbf{21.17} & \textbf{0.72} \\
\midrule
\multicolumn{9}{l}{\textit{Gaussian noise, $\sigma_y = 0.25$}} \\
BlindDPS~\cite{chung2023parallel} & 0.274 & 0.646 & 22.62 & \textbf{0.77} & 0.408 & 0.472 & 19.21 & \textbf{0.68} \\
GibbsDDRM~\cite{murata2023gibbsddrm} & 0.266 & 0.631 & 21.56 & 0.56 & 0.420 & 0.459 & 17.97 & 0.46 \\
FastEM~\cite{laroche2024fastem} & 0.335 & \textbf{0.696} & 23.37 & 0.53 & 0.423 & \textbf{0.560} & 20.66 & 0.47 \\
DCBD & \textbf{0.259} & 0.675 & \textbf{24.08} & 0.75 & \textbf{0.407} & 0.538 & \textbf{20.91} & \textbf{0.68} \\
\midrule
\multicolumn{9}{l}{\textit{Gaussian noise, $\sigma_y = 0.5$}} \\
BlindDPS~\cite{chung2023parallel} & 0.313 & 0.601 & 21.22 & \textbf{0.68} & \textbf{0.460} & 0.429 & 18.28 & \textbf{0.58} \\
GibbsDDRM~\cite{murata2023gibbsddrm} & 0.341 & 0.544 & 18.86 & 0.33 & 0.478 & 0.429 & 16.27 & 0.31 \\
FastEM~\cite{laroche2024fastem} & 0.350 & \textbf{0.666} & 22.38 & 0.43 & 0.464 & \textbf{0.528} & 20.03 & 0.37 \\
DCBD & \textbf{0.301} & 0.632 & \textbf{22.53} & 0.58 & 0.462 & 0.505 & \textbf{20.12} & 0.57 \\
\midrule
\multicolumn{9}{l}{\textit{Gaussian noise, average over $\sigma_y$}} \\
\textcolor{gray}{Measurement} & 0.551 & 0.316 & 18.99 & -- & 0.554 & 0.264 & 17.51 & -- \\
BlindDPS~\cite{chung2023parallel} & 0.245 & 0.679 & 23.70 & \textbf{0.80} & 0.373 & 0.513 & 20.01 & 0.73 \\
GibbsDDRM~\cite{murata2023gibbsddrm} & 0.252 & 0.668 & 23.04 & 0.61 & 0.420 & 0.462 & 18.63 & 0.51 \\
FastEM~\cite{laroche2024fastem} & 0.317 & 0.704 & 24.05 & 0.60 & 0.393 & 0.583 & 21.41 & 0.56 \\
DCBD & \textbf{0.229} & \textbf{0.732} & \textbf{25.45} & 0.79 & \textbf{0.366} & \textbf{0.588} & \textbf{21.86} & \textbf{0.74} \\
DCBD, with reference kernel & 0.203 & 0.772 & 27.64 & 1.00 & 0.308 & 0.659 & 24.22 & 1.00 \\
\midrule
\multicolumn{9}{l}{\textit{Poisson noise, 10 photons}} \\
BlindDPS~\cite{chung2023parallel} & 0.301 & 0.617 & 21.67 & \textbf{0.71} & \textbf{0.441} & 0.442 & 18.52 & \textbf{0.62} \\
GibbsDDRM~\cite{murata2023gibbsddrm} & 0.460 & 0.447 & 17.40 & 0.28 & 0.589 & 0.259 & 13.81 & 0.23 \\
FastEM~\cite{laroche2024fastem} & 0.350 & \textbf{0.674} & 22.59 & 0.45 & 0.453 & \textbf{0.537} & 20.16 & 0.37 \\
DCBD & \textbf{0.290} & 0.645 & \textbf{23.02} & 0.64 & 0.445 & 0.515 & \textbf{20.39} & 0.60 \\
\midrule
\multicolumn{9}{l}{\textit{Poisson noise, 20 photons}} \\
BlindDPS~\cite{chung2023parallel} & 0.281 & 0.637 & 22.29 & \textbf{0.75} & \textbf{0.416} & 0.472 & 19.16 & \textbf{0.67} \\
GibbsDDRM~\cite{murata2023gibbsddrm} & 0.425 & 0.480 & 18.38 & 0.37 & 0.567 & 0.275 & 14.18 & 0.27 \\
FastEM~\cite{laroche2024fastem} & 0.341 & \textbf{0.690} & 23.12 & 0.50 & 0.436 & \textbf{0.548} & 20.50 & 0.44 \\
DCBD & \textbf{0.269} & 0.668 & \textbf{23.81} & 0.73 & 0.424 & 0.526 & \textbf{20.72} & 0.65 \\
\midrule
\multicolumn{9}{l}{\textit{Poisson noise, 40 photons}} \\
BlindDPS~\cite{chung2023parallel} & 0.264 & 0.658 & 22.96 & \textbf{0.80} & \textbf{0.394} & 0.491 & 19.56 & \textbf{0.70} \\
GibbsDDRM~\cite{murata2023gibbsddrm} & 0.387 & 0.515 & 19.45 & 0.46 & 0.547 & 0.288 & 14.68 & 0.33 \\
FastEM~\cite{laroche2024fastem} & 0.328 & \textbf{0.703} & 23.62 & 0.55 & 0.413 & \textbf{0.568} & 20.88 & 0.51 \\
DCBD & \textbf{0.251} & 0.687 & \textbf{24.46} & 0.77 & 0.400 & 0.542 & \textbf{21.12} & \textbf{0.70} \\
\midrule
\multicolumn{9}{l}{\textit{Poisson noise, 100 photons}} \\
BlindDPS~\cite{chung2023parallel} & 0.242 & 0.681 & 23.71 & \textbf{0.84} & \textbf{0.364} & 0.520 & 20.10 & \textbf{0.76} \\
GibbsDDRM~\cite{murata2023gibbsddrm} & 0.337 & 0.563 & 20.92 & 0.57 & 0.514 & 0.313 & 15.76 & 0.42 \\
FastEM~\cite{laroche2024fastem} & 0.309 & 0.715 & 24.21 & 0.62 & 0.388 & 0.585 & 21.33 & 0.58 \\
DCBD & \textbf{0.237} & \textbf{0.763} & \textbf{25.69} & 0.82 & 0.380 & \textbf{0.595} & \textbf{21.76} & 0.73 \\
\midrule
\multicolumn{9}{l}{\textit{Poisson noise, 255 photons}} \\
BlindDPS~\cite{chung2023parallel} & 0.225 & 0.702 & 24.39 & 0.85 & \textbf{0.343} & 0.541 & 20.56 & \textbf{0.79} \\
GibbsDDRM~\cite{murata2023gibbsddrm} & 0.286 & 0.620 & 22.70 & 0.67 & 0.479 & 0.353 & 17.23 & 0.51 \\
FastEM~\cite{laroche2024fastem} & 0.294 & 0.726 & 24.78 & 0.66 & 0.371 & 0.599 & 21.73 & 0.63 \\
DCBD & \textbf{0.211} & \textbf{0.783} & \textbf{26.33} & \textbf{0.86} & \textbf{0.343} & \textbf{0.625} & \textbf{22.47} & \textbf{0.79} \\
\bottomrule
\end{tabular}
\end{table}

\endgroup

\FloatBarrier
\subsection{Ablation studies}
\label{sec:supp_ablation}

\paragraph{Kernel restart and image refinement.} We vary one component at a time relative to the full sampler with its efficiency settings disabled (\cref{tab:components}). The comparison averages 1{,}080 image--kernel--noise cases across both datasets, with three kernels per dataset and all six Gaussian noise levels. Removing the kernel restart raises LPIPS by 0.028, the largest increase. Restricting exact updates to levels below freezing raises LPIPS by 0.013, which supports using them throughout refinement.

Warm-started refinement, half-precision image inference, and CUDA-graph replay reduce runtime with LPIPS changes of at most 0.003 on this subset. The unoptimized sampler runs joint estimation and refinement separately. Measured on one NVIDIA A10 at batch size~1 and averaged over $\sy = 0.05$ and $0.5$, it takes 18.8\,s per image on FFHQ and 37.8\,s on ImageNet.
\begin{table}[!ht]
\centering
\caption{Kernel restart and image-refinement ablations under Gaussian noise. $\Delta$ denotes the change from the unoptimized sampler. NFE counts image-network evaluations. Time is in seconds per image at batch size~1.}
\label{tab:components}
\footnotesize
\setlength{\tabcolsep}{2pt}
\begin{tabular}{l c c c}
\toprule
Variant & $\Delta$LPIPS & $\Delta$NFE & $\Delta$time (s) \\
\midrule
Without kernel restart & $+$0.028 & 0 & $-$4.0 \\
Refinement, exact updates only below the freezing level & $+$0.013 & 0 & $+$0.3 \\
Refinement, Tweedie references only & $+$0.021 & $-$51 & $-$4.2 \\
\bottomrule
\end{tabular}
\end{table}

\paragraph{Sampling design and noise estimation.} We pair each variant with a reference sampler that uses Langevin noise in both chains and the true $\sy$ (\cref{tab:sampling}). Each dataset contributes 180 cases, with 10 images per combination of blur kernel and Gaussian noise level, one kernel per family, and six noise levels. The joint-estimation Tweedie-reference variant uses the larger subset from \cref{tab:components}.

Removing Langevin noise from the kernel chain raises FFHQ LPIPS by 0.059 overall and by 0.131 for camera shake. Langevin perturbations let pixels enter the kernel support from the decoder's dead zone, where the likelihood gradient is zero. Removing image-chain noise or estimating $\sy$ changes LPIPS by at most 0.001 and leaves MNC unchanged at the reported precision. The estimated noise level is within \NsigEstErr\% of $\sy$ in every Gaussian benchmark setting.
\begin{table}[!ht]
\centering
\caption{Sampling and noise-estimation ablations under Gaussian noise. $\Delta$ denotes the change from the reference sampler. Positive $\Delta$LPIPS and negative $\Delta$MNC indicate worse results.}
\label{tab:sampling}
\footnotesize
\setlength{\tabcolsep}{2.2pt}
\begin{tabular}{l cc cc}
\toprule
& \multicolumn{2}{c}{$\Delta$LPIPS} & \multicolumn{2}{c}{$\Delta$MNC} \\
\cmidrule(lr){2-3} \cmidrule(lr){4-5}
Change & FFHQ & ImageNet & FFHQ & ImageNet \\
\midrule
Estimated instead of true $\sigma_y$ & 0.000 & $-$0.001 & 0.00 & 0.00 \\
Image chain without Langevin noise & 0.000 & $-$0.001 & 0.00 & 0.00 \\
Kernel chain without Langevin noise & $+$0.059 & $+$0.030 & $-$0.17 & $-$0.14 \\
Joint estimation, Tweedie references & 0.000 & $+$0.004 & 0.00 & $-$0.01 \\
\bottomrule
\end{tabular}
\end{table}

\begin{table}[!ht]
\centering
\caption{Richardson--Lucy ablations under Poisson noise. Rows specify the replaced updates and whether the true kernel is supplied. Scores average over each dataset's kernels and all five photon counts.}
\label{tab:poisson_rl}
\small
\setlength{\tabcolsep}{3.0pt}
\begin{tabular}{l ccc ccc}
\toprule
& \multicolumn{3}{c}{FFHQ} & \multicolumn{3}{c}{ImageNet} \\
\cmidrule(lr){2-4} \cmidrule(lr){5-7}
Method & LPIPS$\downarrow$ & PSNR$\uparrow$ & MNC$\uparrow$ & LPIPS$\downarrow$ & PSNR$\uparrow$ & MNC$\uparrow$ \\
\midrule
DCBD & 0.248 & 24.82 & 0.76 & 0.476 & 20.32 & 0.67 \\
DCBD, Richardson-Lucy image step & 0.271 & 23.95 & 0.76 & 0.486 & 20.13 & 0.66 \\
DCBD, Richardson-Lucy image and kernel steps & 0.350 & 22.53 & 0.39 & 0.521 & 19.55 & 0.37 \\
\midrule
DCBD, with reference kernel & 0.231 & 26.23 & 1.00 & 0.431 & 21.41 & 1.00 \\
\shortstack[l]{DCBD, with reference kernel,\\\quad Richardson-Lucy image step} & 0.254 & 24.89 & 1.00 & 0.452 & 20.83 & 1.00 \\
\bottomrule
\end{tabular}
\end{table}

\paragraph{Poisson update ablation.} We test one Richardson--Lucy step per level~\cite{richardson1972bayesian,lucy1974iterative} as a Poisson-specific update, averaging over ten images per kernel and photon-count setting (\cref{tab:poisson_rl}). Replacing the image update raises LPIPS by 0.023 on FFHQ and 0.010 on ImageNet with estimated kernels, with at most a 0.01 change in MNC. LPIPS also rises with the true kernel fixed. Replacing both updates drops MNC from 0.76 to 0.39 on FFHQ and from 0.67 to 0.37 on ImageNet.

\begin{table}[!ht]
\centering
\caption{Sampler sensitivity under Gaussian noise. Scores average over three kernels per dataset and all six Gaussian noise levels. Each block varies one setting.}
\label{tab:sensitivity}
\footnotesize
\setlength{\tabcolsep}{2.4pt}
\begin{tabular}{l cccc cccc}
\toprule
& \multicolumn{4}{c}{FFHQ} & \multicolumn{4}{c}{ImageNet} \\
\cmidrule(lr){2-5} \cmidrule(lr){6-9}
Setting & LPIPS$\downarrow$ & SSIM$\uparrow$ & PSNR$\uparrow$ & MNC$\uparrow$ & LPIPS$\downarrow$ & SSIM$\uparrow$ & PSNR$\uparrow$ & MNC$\uparrow$ \\
\midrule
\multicolumn{9}{l}{\textit{Image-update scale $\rho$}} \\
\quad 0.25 & 0.250 & 0.699 & 24.15 & 0.766 & 0.477 & 0.453 & 20.34 & 0.702 \\
\quad 0.35 & 0.237 & 0.715 & 24.58 & 0.766 & 0.460 & 0.465 & 20.56 & 0.702 \\
\quad \textbf{0.5} (default) & 0.233 & 0.727 & 24.93 & 0.766 & 0.448 & 0.473 & 20.70 & 0.702 \\
\quad 0.7 & 0.237 & 0.731 & 25.08 & 0.766 & 0.446 & 0.472 & 20.73 & 0.702 \\
\quad 1 & 0.249 & 0.718 & 24.89 & 0.766 & 0.457 & 0.455 & 20.54 & 0.702 \\
\multicolumn{9}{l}{\textit{Image-reference scale $r_x / \sx$ of the kernel update}} \\
\quad 0.2 & 0.233 & 0.730 & 25.14 & 0.771 & 0.459 & 0.466 & 20.54 & 0.664 \\
\quad \textbf{0.35} (default) & 0.233 & 0.727 & 24.93 & 0.766 & 0.448 & 0.473 & 20.70 & 0.702 \\
\quad 0.5 & 0.234 & 0.723 & 24.73 & 0.754 & 0.445 & 0.477 & 20.77 & 0.717 \\
\quad 0.7 & 0.240 & 0.715 & 24.45 & 0.746 & 0.441 & 0.482 & 20.83 & 0.721 \\
\multicolumn{9}{l}{\textit{Kernel restart point (fraction of the run)}} \\
\quad 0.6 & 0.230 & 0.726 & 24.72 & 0.753 & 0.452 & 0.473 & 20.64 & 0.688 \\
\quad \textbf{0.7} (default) & 0.233 & 0.727 & 24.93 & 0.766 & 0.448 & 0.473 & 20.70 & 0.702 \\
\quad 0.8 & 0.237 & 0.720 & 24.61 & 0.744 & 0.449 & 0.472 & 20.68 & 0.692 \\
\multicolumn{9}{l}{\textit{Image re-annealing level $\sigma_r$}} \\
\quad 5 & 0.233 & 0.728 & 24.94 & 0.766 & 0.447 & 0.473 & 20.69 & 0.702 \\
\quad \textbf{10} (default) & 0.233 & 0.727 & 24.93 & 0.766 & 0.448 & 0.473 & 20.70 & 0.702 \\
\quad 20 & 0.234 & 0.729 & 24.97 & 0.766 & 0.449 & 0.471 & 20.69 & 0.702 \\
\bottomrule
\end{tabular}
\end{table}

\paragraph{Sampler sensitivity.} On the 180-case subset per dataset, we vary one setting at a time from the defaults marked in bold in \cref{tab:sensitivity}. For $\rho$ between 0.35 and 0.7, LPIPS stays within 0.012 of the default. Raising $r_x/\sx$ from 0.35 to 0.7 lowers FFHQ MNC while raising ImageNet MNC, both by about 0.02. Restarting at the default 70\% gives the highest MNC on both datasets. Re-annealing at levels 5 or 20 changes LPIPS by at most 0.001 from the default of 10 at the reported precision.

\paragraph{Conditional kernel updates.} To isolate the effect of integrating out image uncertainty, we replace the collapsed likelihood with one conditioned on either the denoised reference $\hat x_0$ or the preceding event's clean image $x_0$, as in split-Gibbs samplers~\cite{li2025blindpnpdm,hu2026prism}. Both variants omit $|K|^2 R$. We use the same 180 cases per dataset, paired seeds, and equal network budgets (\cref{tab:m3}).

Both conditional updates increase LPIPS and reduce kernel MNC on both datasets and for all three kernel families when averaged over the six noise levels. The 95\% paired bootstrap intervals for those differences exclude zero. For example, conditioning on $x_0$ raises the FFHQ linear-motion LPIPS from 0.206 to 0.294. The largest dataset-level losses occur at $\sy = 0.01$ and $0.05$, where the uncertainty term matters most in this comparison.
\begin{table}[!ht]
\centering
\caption{Collapsed and conditional kernel updates under Gaussian noise. Gaussian, line, and shake denote the blur families. Scores average over all six noise levels. The all column also averages over the three kernels.}
\label{tab:m3}
\footnotesize
\setlength{\tabcolsep}{2.4pt}
\begin{tabular}{l ccc ccc c}
\toprule
& \multicolumn{3}{c}{LPIPS$\downarrow$} & \multicolumn{3}{c}{MNC$\uparrow$} & LPIPS$\downarrow$ \\
\cmidrule(lr){2-4} \cmidrule(lr){5-7} \cmidrule(lr){8-8}
Kernel update & Gaussian & line & shake & Gaussian & line & shake & all \\
\midrule
\multicolumn{8}{l}{\textit{FFHQ}} \\
Collapsed (\method) & 0.203 & 0.206 & 0.291 & 0.964 & 0.679 & 0.655 & 0.233 \\
Conditional on $\hat x_0$ & 0.237 & 0.292 & 0.375 & 0.841 & 0.466 & 0.461 & 0.301 \\
Conditional on $x_0$ & 0.231 & 0.294 & 0.375 & 0.846 & 0.492 & 0.457 & 0.300 \\
\midrule
\multicolumn{8}{l}{\textit{ImageNet}} \\
Collapsed (\method) & 0.390 & 0.430 & 0.525 & 0.922 & 0.662 & 0.522 & 0.448 \\
Conditional on $\hat x_0$ & 0.419 & 0.491 & 0.554 & 0.791 & 0.456 & 0.400 & 0.488 \\
Conditional on $x_0$ & 0.423 & 0.499 & 0.556 & 0.712 & 0.422 & 0.370 & 0.493 \\
\bottomrule
\end{tabular}
\end{table}

\begingroup
\makeatletter
\setlength{\@fptop}{0pt}
\makeatother
\clearpage
\endgroup
\section{Additional qualitative results}
\label{sec:supp_qual}

\begin{figure}[!htp]
\centering
\includegraphics[width=0.94\linewidth]{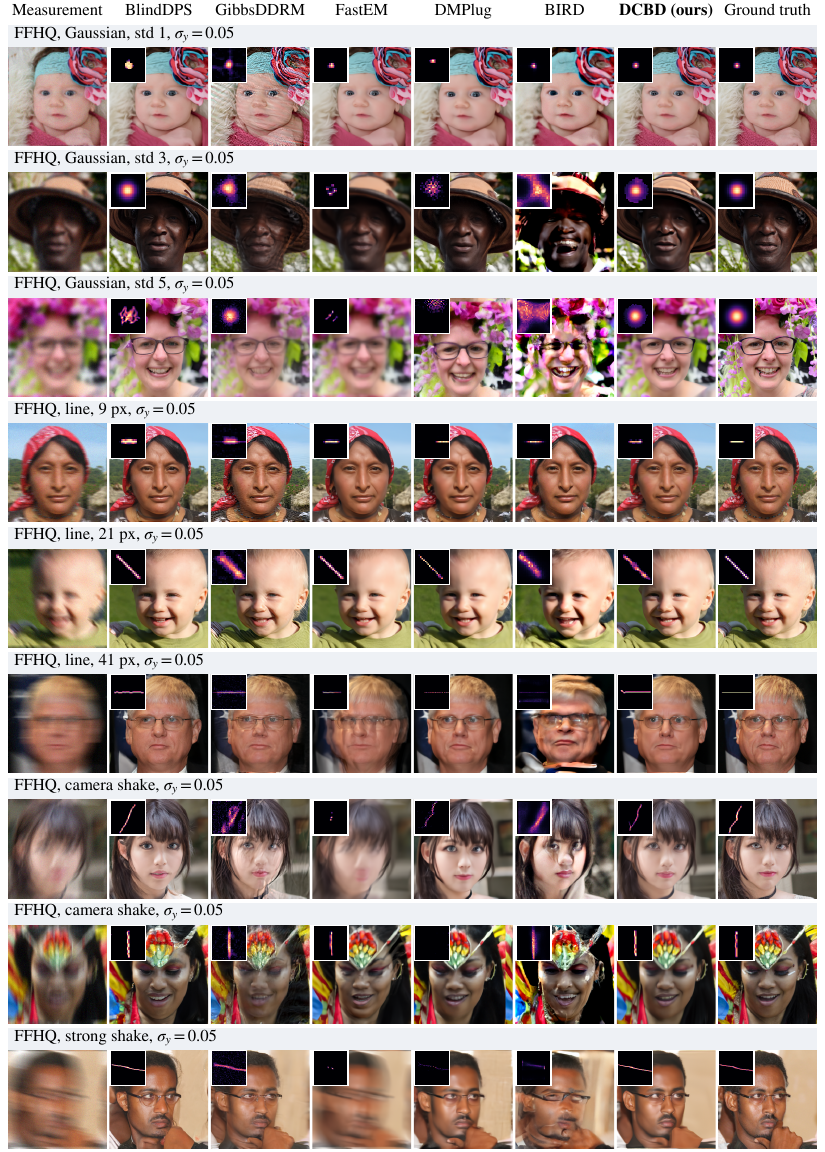}
\caption{\textbf{FFHQ reconstructions at $\sy = 0.05$.} The nine rows show Gaussian blur by increasing width, linear motion by increasing length, and camera shake. Columns show the measurement, six methods, and ground truth.}
\label{fig:supp_ffhq}
\end{figure}

\begin{figure}[t]
\centering
\includegraphics[width=\linewidth]{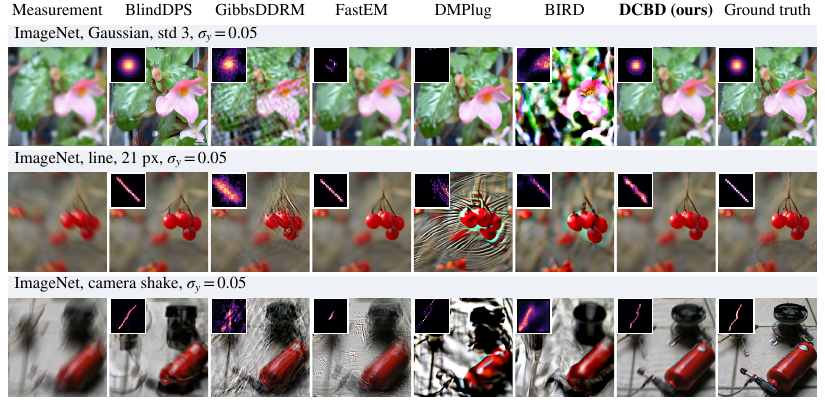}
\caption{\textbf{ImageNet reconstructions at $\sy = 0.05$.} Rows show Gaussian blur, linear motion, and camera shake, with the same columns as \cref{fig:supp_ffhq}.}
\label{fig:supp_imagenet}
\end{figure}

\begin{figure}[t]
\centering
\includegraphics[width=\linewidth]{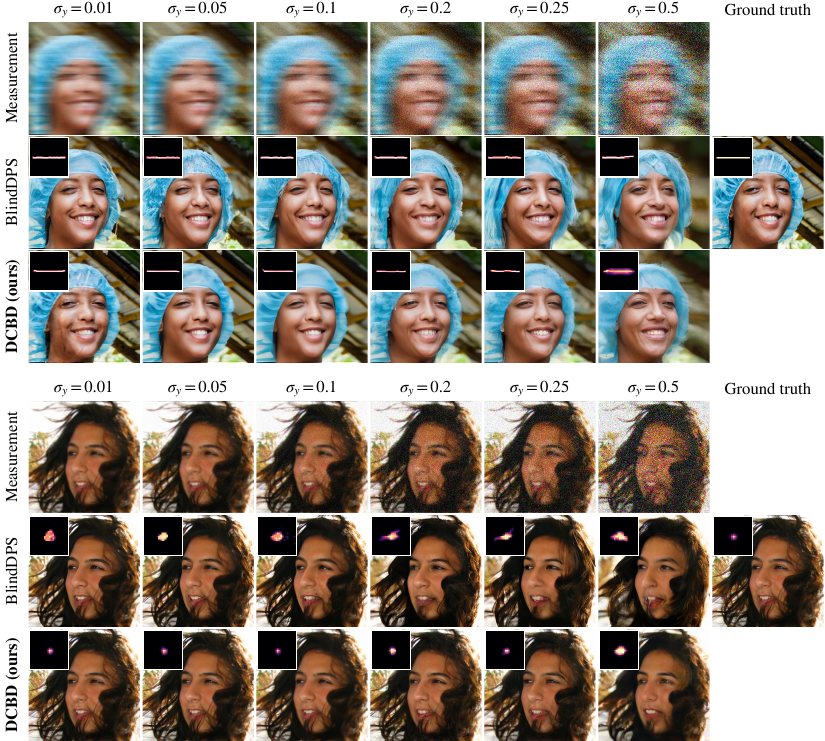}
\caption{\textbf{FFHQ reconstructions across Gaussian noise levels.} The upper example uses linear motion and the lower example uses Gaussian blur. Rows show the measurement, BlindDPS, and \method. Columns sweep $\sy$ from 0.01 to 0.5 and end with ground truth.}
\label{fig:supp_noise}
\end{figure}

\Cref{fig:supp_ffhq,fig:supp_imagenet} extend Fig.~2 to every benchmark kernel at $\sy = 0.05$. These examples show residual blur when estimated kernels cover less than the true blur extent. \Cref{fig:supp_noise} complements the ImageNet noise sweep in Fig.~3 with two FFHQ examples, holding the image and kernel fixed within each sweep. In every reconstruction grid, insets show the estimated kernels and the true kernel in the ground-truth column.

